\documentclass[aps,pra,reprint,twocolumn,amsmath,amssymb,citeautoscript,longbibliography]{revtex4-1}
\usepackage{graphicx}
\usepackage{dcolumn}
\usepackage{bm}
\usepackage{latexsym,epsfig}
\usepackage{graphicx}
\usepackage{verbatim}
\usepackage{comment}
\usepackage{amsmath}
\usepackage{amssymb}
\usepackage{physics}
\usepackage{stmaryrd}
\usepackage{color}
\usepackage{epstopdf}
\usepackage{grffile}
\usepackage{lipsum}
\usepackage{enumitem}
\usepackage{ulem}

\usepackage[dvipsnames]{xcolor}
\DeclareGraphicsExtensions{.eps}

\newcommand{\beq}{\begin{equation}}
\newcommand{\eeq}{\end{equation}}
\newcommand{\bea}{\begin{eqnarray}}
\newcommand{\eea}{\end{eqnarray}}
\newcommand{\ben}{\begin{eqnarray*}}
\newcommand{\een}{\end{eqnarray*}}
\newcommand{\bfig}{\begin{figure}}
\newcommand{\efig}{\end{figure}}

\usepackage{hyperref}
\hypersetup{
    colorlinks=true,      
    urlcolor=blue,
    citecolor=blue,
    linkcolor=blue
}

\begin{document}

\title{Engineering Polaronic Localization through Site-Dependent Electron-Phonon Coupling in a Quasiperiodic Lattice}

\author{Soumya Ranjan Padhi$^{1, 2, 3}$, Souvik Roy$^{2,3,4}$, Hemant Kumar Sharma$^{2, 5}$, Tapan Mishra $^{2,3}$}


\affiliation{$^1$Institute of Atomic and Molecular Sciences, Academia Sinica, Taipei, 10617, Taiwan}

\affiliation{$^2$ School of Physical Sciences, National Institute of Science Education and Research, Jatni 752050, India}

\affiliation{$^3$ Homi Bhabha National Institute, Training School Complex, Anushaktinagar, Mumbai 400094, India}
\affiliation{$^4$School of Basic Sciences, Indian Institute of Technology Bhubaneswar, Odisha 752050, India}
\affiliation{$^5$Department of Physics, United Arab Emirates University, P.O. Box 15551 Al-Ain, United Arab Emirates}

\date{\today}

\begin{abstract}
We investigate localization phenomena in a one-dimensional quasiperiodic 
lattice with spatially modulated electron-phonon coupling. Using the Lang-Firsov transformation, we derive an effective polaronic Hamiltonian, in which the renormalization of both the quasiperiodic potential and hopping amplitudes breaks the self-duality of the Aubry-Andr\'e model. This leads to a pronounced reentrant localization-delocalization transition, accompanied by intermediate regimes coexisting with localized and extended states. The resulting localization properties are characterized through spectral analysis, participation ratios, and wave-packet dynamics. In the interacting regime, on the other hand, we show that the reentrant single-particle features are progressively suppressed with increasing interaction strength and particle density. At half filling, increasing quasiperiodic modulation drives the system from an ergodic regime towards a many-body localized regime. These findings establish spatially modulated electron-phonon coupling as a mechanism for controlling reentrant localization and its evolution in interacting quasiperiodic systems.

\end{abstract}

\maketitle

\section{Introduction} 
\label{sec:intro}

Quasiperiodic lattices provide a powerful setting for exploring localization and transport phenomena beyond the conventional disorder paradigm. Unlike random disorder, which localizes all single-particle states in low in the presence of arbitrarily weak disorder under the standard noninteracting assumptions~\cite{Anderson_1958, Gang_of_four_1979}, quasiperiodic potentials can support a sharp transition between extended and localized states. A paradigmatic example is the Aubry–André (AA) model, which exhibits a localization transition at a critical potential strength owing to its self-duality~\cite{Aubry_1980}. This important property makes the AA model a fundamental reference for understanding localization in deterministic aperiodic systems.

Beyond the AA limit, generalized quasiperiodic models can host a much richer spectral structure. Extended-range hopping, deformed quasiperiodic potentials, and other modifications can produce energy-dependent mobility edges (MEs), separating localized and extended eigenstates within the same spectrum~\cite{ME_bich_sarma_2017, ME_Incomm_Opt_sarma2010, Pedro_2023, PRB_GME_sarma_2023, Loc_AA_non-nerest, Auditya_2021, Tanay_PRE_2020, Tanay_PRR_2020, Sarma1988, Sarma2009, Holthaus2007, Wang2020PRL, Archak, Chiaracane_2020, Ayan_Sahoo_PRB_2025, Ayan_Sahoo_PRBL_2024}. Recent studies have further revealed reentrant localization–delocalization transitions, critical and multifractal states, and unconventional transport behavior~\cite{Santos_prl_2019, Roy_prl_2021, Roy2022,  padhan_prbl_2022,Sanchayan_2025}. These developments demonstrate that quasiperiodicity offers a versatile route to engineer localization phenomena beyond the single critical point of the AA model. Such physics has also been explored experimentally in photonic lattices~\cite{GAO202558, Lahini_2009_prl, Elshaari_mosaic, Rechtsman_2023_reentarnt}, electric circuits~\cite{Ganguly2023, Zhang_PrB_circuit}, ultracold atoms~\cite{expt_Int_ME_GAA, Ozawa2019, Meier2016, Gadway2015, Immanuel_prl_2018}, Rydberg atom arrays~\cite{yoshida2024proposalexperimentalrealizationquantum}, and superconducting circuits~\cite{Roushan2017, Li2023}.

Many studies of quasiperiodic localization have focused primarily on static single-particle potentials, leaving the role of lattice degrees of freedom comparatively less explored. In quantum materials and engineered quantum systems, electron-phonon (el-ph) coupling plays a central role in charge transport, superconductivity, and polaron formation~\cite{Holstein1959,LangFirsov1963,Mahan2000,Sharma2024,Sharma2026}. Phonon dressing modifies coherent particle motion through the renormalization of electronic hopping and quasiparticle properties, while phonon-assisted processes contribute to transport and scattering~\cite{LangFirsov1963,Holstein1959II,Fehske2000,Sharma2024}. In particular, theoretical studies of nonlocal electron-phonon coupling demonstrate that the spatial structure of the coupling can substantially modify polaron dispersion, effective mass, spectral properties, and transport response~\cite{Fehske2000}. At this stage a natural question arises concerning the interplay between spatially modulated el-ph coupling and the quasiperiodic potential, which is expected to modify the localization landscape, potentially giving rise to phenomena beyond those captured by the conventional Aubry-Andr\'e (AA) model.

In this work, we investigate polaronic localization in a one-dimensional quasiperiodic lattice with spatially modulated el-ph coupling. Starting from a Holstein-type Hamiltonian~\cite{Holstein1959, Holstein1959II}, we show that the Lang-Firsov transformation~\cite{LangFirsov1963,Mahan2000} yields an effective single-particle description in which both the onsite quasiperiodic potential and hopping amplitudes acquire nontrivial polaronic renormalizations. This interplay gives rise to extended, localized, and coexistence regimes, along with a pronounced reentrant localization-delocalization transition driven by the spatial modulation of the el-ph coupling in the spectrum. Subsequently, we examine the stability of this re-entrant localization in the presence of inter-particle interaction by going to many-particle regime. We show that the interactions and finite particle density progressively suppress the reentrant behaviour found in the single-particle limit. Moreover, at half filling, increasing the quasiperiodic modulation instead drives the system from an ergodic regime toward a many-body localized phase. These findings demonstrate how spatially modulated el-ph coupling can control localization behavior in quasiperiodic systems and how interactions reshape the resulting localization phenomena in the many-body regime.

The remainder of the paper is organized as follows. Section~\ref{model} introduces the model Hamiltonian and the theoretical framework, including the Lang-Firsov transformation used to derive the effective polaronic description. Section~\ref{results} presents the numerical results and discussions, addressing the noninteracting and interacting regimes. Finally, Section~\ref{conclusion} summarizes the main findings and conclusions.

\section{Model and Theoretical Formulation}
\label{model}

We consider a one-dimensional chain of spinless fermions coupled locally to optical phonons in the presence of a quasiperiodic potential modulation. 
The Hamiltonian that describes the system is given by 
\begin{align}
\mathcal{H}
&=
-J\sum_i
\left(c_i^\dagger c_{i+1}+\mathrm{H.c.}\right)
+\sum_i \epsilon_i n_i
\nonumber\ \\
&\quad
+\omega_0\sum_i b_i^\dagger b_i
+\sum_i g_i n_i(b_i^\dagger+b_i),
\label{eq1}
\end{align}
where $c_i^\dagger$ ($c_i$) creates (annihilates) a spinless fermion at site $i$ and  $n_i=c_i^\dagger c_i$ is the number operator. Here, $J$ is the nearest-neighbor hopping amplitude 
and $\omega_0$ is the local phonon frequency. The quasiperiodic potential is chosen as
\begin{equation}
\epsilon_i=\lambda_1\cos(2\pi\beta i+\phi),
\label{eq2}
\end{equation}
where $\beta=(\sqrt{5}-1)/2$ is the golden-mean ratio and $\phi$ is an arbitrary phase. The last term in Eq. 1 describes the local fermion-phonon coupling, where $b_i^\dagger$ ($b_i$) creates (annihilates) a phonon at site $i$. Unlike the conventional Holstein model, in which the coupling is spatially uniform, we consider a quasiperiodically modulated coupling,
\begin{equation}
g_i=\lambda_2\cos(2\pi\beta i+\phi),
\label{eq3}
\end{equation}
with $\lambda_2$ controlling its strength. To obtain an effective description of the fermions, we eliminate the linear fermion-phonon coupling using the Lang-Firsov transformation as shown below. 


The el-ph coupling can be treated using the canonical Lang-Firsov transformation~\cite{LangFirsov1963,Mahan2000},
\begin{equation}
\widetilde{\mathcal{H}}
=e^S\mathcal{H}e^{-S},
\label{eq4}
\end{equation}
with the generator
\begin{equation}
S=\sum_i\alpha_i n_i(b_i^\dagger-b_i),
\qquad
\alpha_i=\frac{g_i}{\omega_0}.
\label{eq5}
\end{equation}
Physically, this transformation shifts the equilibrium position of each local oscillator according to the fermion occupation. It therefore provides a convenient description in terms of phonon-dressed particles, or polarons.

\begin{figure*}[t]
\centering
\includegraphics[width=2.0\columnwidth]{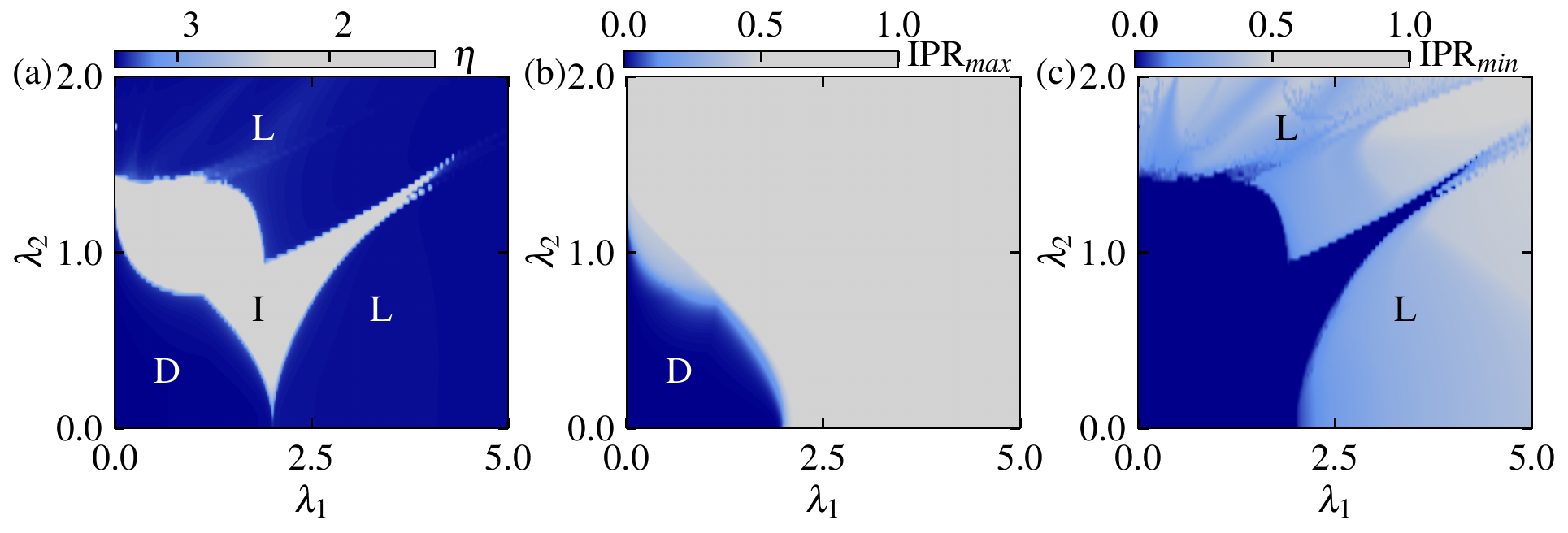}
\caption{(a) Phase diagram in the $\lambda_2$–$\lambda_1$ plane, where the parameter $\eta$ marks the intermediate (I) phase. (b) The delocalized (D) region is identified using the maximum IPR (IPR$_{max}$), and (c) the localized (L) region is identified using the minimum IPR (IPR$_{min}$). The results are shown for system size $L = 2584$.}
\label{fig:fig1}
\end{figure*}

Using the Baker-Campbell-Hausdorff expansion, the phonon operators transform as
\begin{align}
e^S b_j e^{-S}
&=b_j-\alpha_j n_j,\
e^S b_j^\dagger e^{-S}
&=b_j^\dagger-\alpha_j n_j.
\label{eq6}
\end{align}
The fermionic operators acquire a corresponding phonon-dressing factor,
\begin{align}
e^S c_j e^{-S}
&=c_jX_j,\
e^S c_j^\dagger e^{-S}
=X_j^\dagger c_j^\dagger,
\label{eq7}
\end{align}
where
\begin{equation}
X_j=
\exp[-\alpha_j(b_j^\dagger-b_j)]
\label{eq8}
\end{equation}
is the local phonon displacement operator.

For the local el–ph part of the Hamiltonian,
\begin{equation}
    \mathcal{H}_{el-ph} = \sum_i \epsilon_i n_i
+\omega_0\sum_i b_i^\dagger b_i
+\sum_i g_i n_i(b_i^\dagger+b_i),
\label{eq9}
\end{equation}
the choice $\alpha_i=g_i/\omega_0$ removes the explicit el–ph coupling. The transformed local Hamiltonian becomes
\begin{equation}
    \mathcal{H}_{el-ph} = \sum_i (\epsilon_i - \omega_0 \alpha_i^2) n_i + \omega_0 b_i^\dagger b_i
    \label{eq10}
\end{equation}
Therefore, the effective onsite energy is
\begin{equation}
\epsilon_i^{\text{eff}} = \epsilon_i-\omega_0\alpha_i^2.
\label{eq11}
\end{equation}
This result is particularly important for the present problem because a spatially varying el-ph coupling produces a spatially varying polaronic energy shift. The quasiperiodic potential is therefore modified not only by its original modulation but also by the phonon-induced dressing. 
The hopping term is also modified by the Lang–Firsov transformation. Starting from
\begin{equation}
    \mathcal{H}_t = -J\sum_i (c_i^\dagger c_{i+1} + H.c.) 
    \label{eq12}
\end{equation}
we obtain, the motion of a fermion is accompanied by a change in the surrounding phonon cloud. This is the origin of the polaronic renormalization of the hopping. With this Eq.~\ref{eq12} becomes
\begin{align}
\mathcal{H}_t=-J\sum_i
\left(
c_i^\dagger c_{i+1}
X_i^\dagger X_{i+1}
+\mathrm{H.c.}
\right) \nonumber \\  
= J\exp\left[
-\frac{1}{2}
\left(
\alpha_i^2+\alpha_{i+1}^2
\right)
\right](c_i^\dagger c_{i+1} + H.c.)
\label{eq13}
\end{align}

Thus, the LF transformation modifies the particle motion through polaronic dressing resulting in an effective Hamiltonian, 
\begin{align}
\mathcal{H}_{\mathrm{eff}}
&=
-\sum_i
J_{i,i+1}^{\mathrm{eff}}
\left(
c_i^\dagger c_{i+1}
+\mathrm{H.c.}
\right)
+\sum_i
\epsilon_i^{\mathrm{eff}} n_i.
\label{eq14}
\end{align}

This effective Hamiltonian contains two essential parts: a quasiperiodic onsite potential and spatially modulated polaronic dressing.
The phonon-induced modulation of both the onsite potential and hopping produces a spatial structure that is qualitatively different from the standard Aubry-Andr\'e model. In particular, the simultaneous renormalization of these two terms breaks the simple self-duality of the AA model and allows for mobility edges and reentrant localization-delocalization transitions.


In the following, we first study the non-interacting $(V=0)$ limit to identify the localization-delocalization behavior generated by the spatially modulated el-ph coupling.

\section{Results}
\label{results}




\begin{figure*}[t]
\centering
\includegraphics[width=2.0\columnwidth]{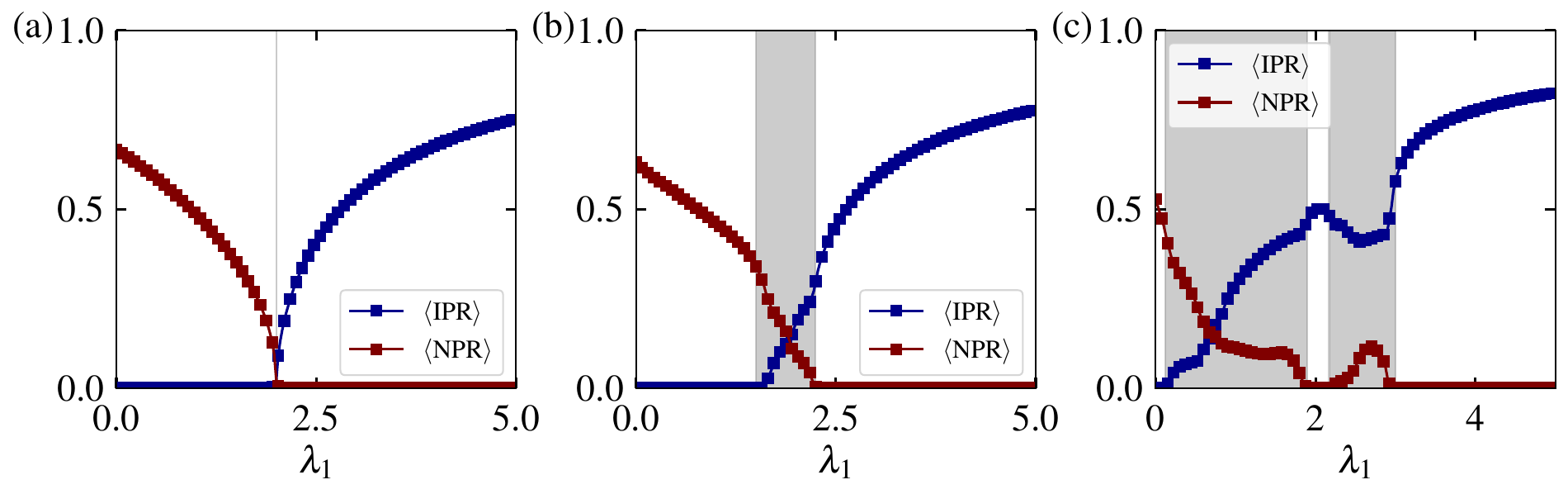}
\caption{(a-c) Average IPR (blue) and NPR (red) versus quasiperiodic strength $\lambda_1$ with $\lambda_2=0, 0.5$ and $1.0$. The shaded gray region indicates the intermediate region. Here, the system size is $L=2584$.}
\label{fig:fig2}
\end{figure*}

To determine the localization behavior of the system, we begin by solving the single-particle Schr\"odinger equation 
$\mathcal{H}\psi = E\psi.$
Solving this eigenvalue problem yields the complete set of eigenenergies along with their corresponding normalized eigenstates, which form the foundation for analyzing the spatial structure of the wavefunctions. The localization properties are quantified using two standard measures the inverse participation ratio (IPR) and the normalized participation ratio (NPR). The IPR for the \(n\)-th eigenstate is defined as,
\begin{equation}
    \text{IPR}_n = \sum_{i} \left| \psi^{(n)}_i \right|^4 ,
\end{equation}
where a finite value indicates that the state is concentrated over a few lattice sites, signaling localization, while extended states spread over the entire system and yield \(\text{IPR} \sim 1/L\). Complementing this, the NPR is defined as,
\begin{equation}
    \text{NPR}_n = \frac{1}{L\times\, \text{IPR}_n},
\end{equation}
which remains finite for extended states and scales as \(1/L\) for localized ones. 
To characterize the global behavior of the system, we compute the averaged values of the IPR and NPR over all eigenstates. These quantities provide an overall indication of whether the spectrum is predominantly localized, extended, or intermediate. Using them, we define
\begin{equation}
    \eta = \log_{10}\!\left( \langle \mathrm{IPR} \rangle \times \langle \mathrm{NPR} \rangle \right).
\end{equation}
which helps in identifying regimes where localized and extended states coexist.
Figure~\ref{fig:fig1} shows the phase diagrams of the system in the $(\lambda_{1},\lambda_{2})$ plane. In Fig.~\ref{fig:fig1}(a), the parameter $\eta$ highlights the intermediate (I) phase as a clearly visible gray region. However, $\eta$ alone cannot distinguish between the fully delocalized (D) and fully localized (L) regimes, since both give rise to similar (blue) values. To separate these phases, we examine the extremal IPR values across the spectrum. Fig.~\ref{fig:fig1}(b) and (c) present the maximum and minimum IPR, $\mathrm{IPR}{\max}$ and $\mathrm{IPR}{\min}$, respectively. In the delocalized region, $\mathrm{IPR}{\max}$ remains extremely small, producing a uniform blue region in Fig.~\ref{fig:fig1}(b). Conversely, $\mathrm{IPR}{\min}$ becomes significant only when even the most extended state is localized, thereby identifying the L phase as the light gray region in Fig.~\ref{fig:fig1}(c). Together, these complementary diagnostics reveal the complete phase structure of the model: D, L, and I phases where localized and extended states coexist. This combined analysis illustrates the rich localization behavior arising from the competition between $\lambda_{1}$ and $\lambda_{2}$.

The physical origin of these phases can be understood in terms of el-ph coupling and polaron formation. 
In the present model, the parameter $\lambda_{2}$ controls the strength of the site-dependent el-ph interaction. As $\lambda_{2}$ increases, the fermion becomes increasingly dressed by local lattice distortions, leading to the formation of small polarons. This polaronic dressing generates a site-dependent polaron binding energy and an exponential suppression of the effective hopping amplitude, which enhances localization. 
At weak coupling, the fermion remains only weakly dressed, and the system supports extended states, giving rise to the delocalized phase. 
At strong coupling, small-polaron formation dominates, resulting in a fully localized phase. At intermediate coupling strengths, the competition between quasiperiodicity and polaronic renormalization produces a coexistence regime in which localized and extended states appear simultaneously.
Together, these complementary diagnostics reveal the complete phase structure of the model, consisting of D, L, and I phases, and demonstrate how spatially modulated el-ph coupling provides a natural mechanism for engineering rich polaronic localization phenomena in quasiperiodic systems.

As seen in the phase diagram, when $\lambda_{2}=0$, Eq.~(\ref{eq1}) reduces to the standard Aubry-Andr\'e model. In this limit, the system displays the characteristic sharp localization transition at the self-dual point $\lambda_1 = 2$, where all eigenstates simultaneously switch from delocalized to localized. This basic behavior is illustrated in Fig.~\ref{fig:fig2}(a), where the averaged IPR and NPR are plotted as functions of the disorder strength $\lambda_{1}$ using red and blue squares with solid lines, respectively. Both quantities clearly reflect the sharp transition at the self-dual point. When the el-ph interaction is introduced, the particle effectively behaves as a polaron, leading to modified hopping amplitudes and on-site potentials. As a result, increasing $\lambda_{2}$ breaks the self-duality of the original Aubry-Andr\'e model. This generates an intermediate region in which both $\langle \mathrm{IPR} \rangle$ and $\langle \mathrm{NPR} \rangle$ remain finite. In this regime, the delocalized region gradually shrinks while the localized region expands, as illustrated in Fig.~\ref{fig:fig2}(b). Upon further increasing $\lambda_{2}$ as shown in Fig.~\ref{fig:fig2}(c), we observe an even more intriguing behavior in the polaron localization transition. Starting from delocalized states at small quasiperiodic potential strength $\lambda_{1}$, the system becomes localized only after passing through two distinct intermediate regions as $\lambda_{1}$ is increased. This leads to a clear reentrant localization transition. Such reentrant behavior arises solely due to the site-dependent quasiperiodic contribution of the el-ph coupling, controlled by $\lambda_{2}$, which reshapes the effective potential experienced by the polaron.

\begin{figure}[b]
\centering
\includegraphics[width=1.0\columnwidth]{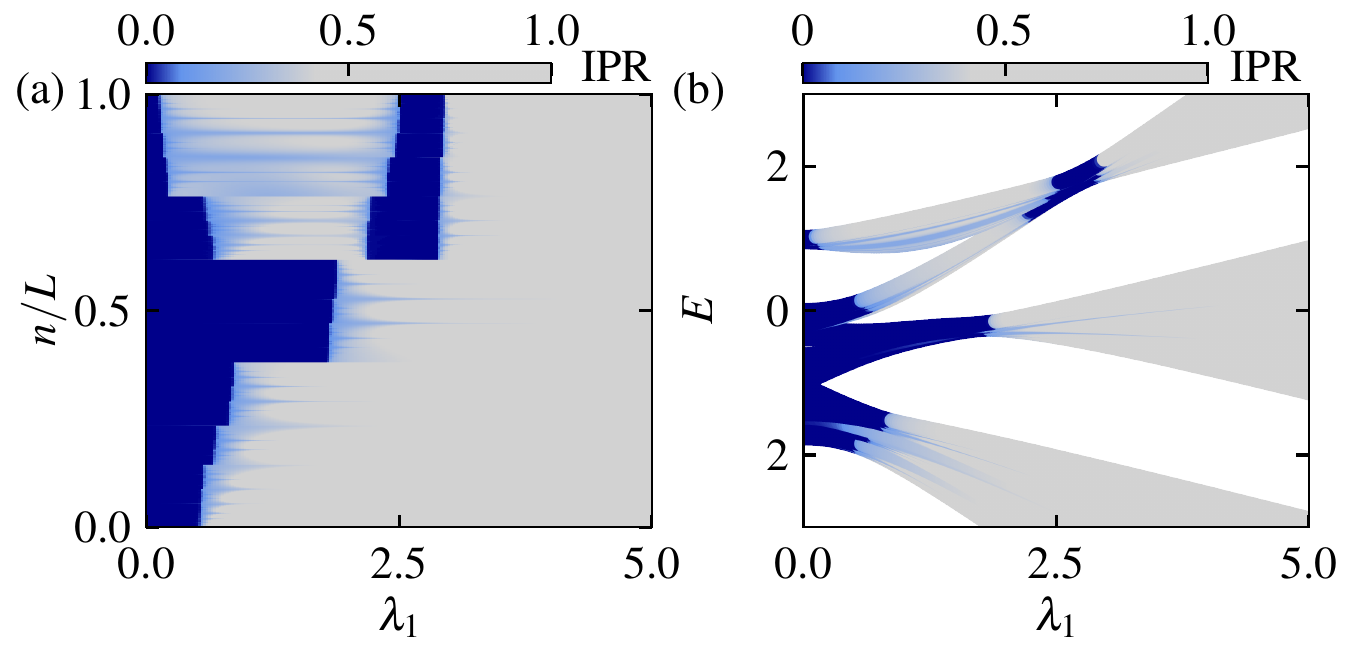}
\caption{(a) Eigenstate index $(n/L)$ and (b) eigenenergies $(E)$ shown as a function of the quasiperiodic potential strength $(\lambda_1)$ with corresponding IPR values. Here, the system size is $L=2584$, $\lambda_2=1$.}
\label{fig:fig3}
\end{figure}
To gain a deeper understanding of the reentrant localization behavior, we now examine the localization properties of individual eigenstates. Figure~\ref{fig:fig3}(a) shows the IPR of each eigenstate as a function of the quasiperiodic potential strength $\lambda_1$ for $\lambda_2=1$. This state-resolved picture reveals that the localization does not change uniformly across the spectrum. Instead, localized states appear in different parts of the spectrum as $\lambda_1$ is varied, while other states remain extended. As a result, the system naturally develops regimes in which localized and extended states coexist.
A clearer picture emerges from the corresponding energy-resolved spectrum shown in Fig.~\ref{fig:fig3}(b). The eigenenergies evolve continuously with $\lambda_1$, while the IPR indicates that different energy regions acquire different localization properties. In particular, the localized states are reorganized as the quasiperiodic potential is increased, rather than following a simple monotonic transition from an entirely extended to an entirely localized spectrum. This redistribution of localized and extended states provides a microscopic picture of the intermediate phases identified from the averaged IPR and NPR as shown in Fig.~\ref{fig:fig2}(c). Most importantly, at sufficiently strong el-ph coupling, the localization pattern changes nonmonotonically with $\lambda_1$. States that become localized in one range of $\lambda_1$ can become extended again upon further increasing the quasiperiodic potential, leading to the reentrant behavior.

\begin{figure}[t]
\centering
\includegraphics[width=1.0\columnwidth]{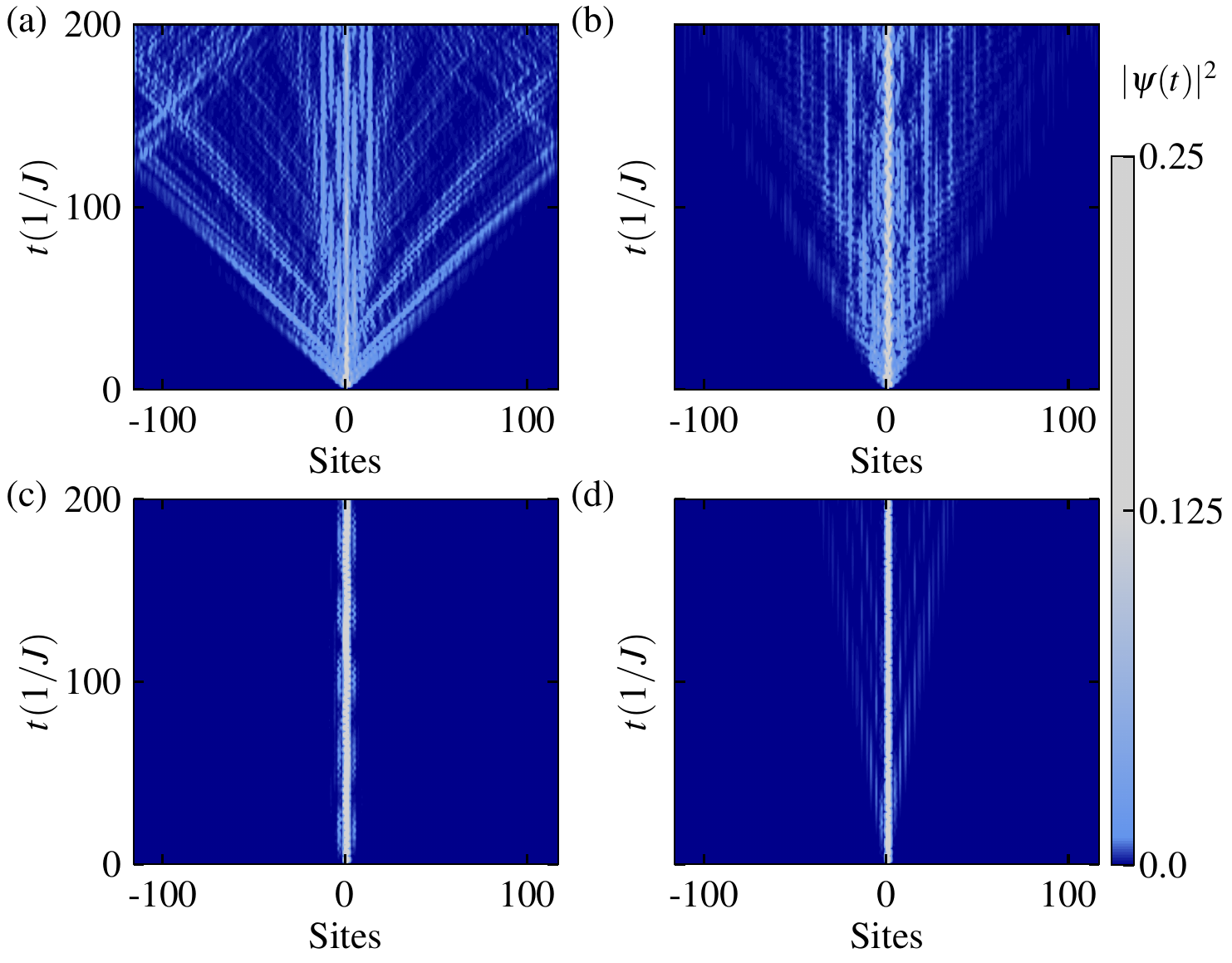}
\caption{Probability density \( |\psi(t)|^2 \) plotted versus lattice site and time for a system of size \(L=233\). (a)-(d) correspond to the extended, intermediate, localized, and intermediate regimes with \(\lambda_1=0.1,\,0.7,\,2.05,\) and \(2.7\), respectively.}
\label{fig:fig4}
\end{figure}

To further demonstrate how this localization structure manifests itself in real-space transport, we study the real-time dynamics of a single particle wave packet. This provides a direct dynamical probe of the different
phases. We initialize the particle at the center of the lattice,
\begin{equation}
    |\psi(0)\rangle = |j_0\rangle,
\end{equation}
with $j_0=L/2$, and evolve the state according to
\begin{equation}
    |\psi(t)\rangle = e^{-iHt}|\psi(0)\rangle,
\end{equation}
where $\hbar=1$. Since the Hamiltonian describes a single-particle problem, the wave function can be written in the site basis as $
    |\psi(t)\rangle = \sum_{j=1}^{L}\psi_j(t)|j\rangle ,
$
where $\psi_j(t)$ is the time-dependent amplitude at site $j$. The spreading
of the wave packet is then characterized by the probability density
$|\psi_j(t)|^2$.
To visualize these dynamics, Figs.~\ref{fig:fig4}(a)–(d) show color maps of \( |\psi_{j}(t)|^{2} \) as functions of lattice site index \( j \) and time \( t \) for a system of size \( L = 233 \). Each panel corresponds to a different value of the quasiperiodic potential strength \( \lambda_{1} \), enabling us to clearly contrast the dynamical signatures of the extended, intermediate, and localized regimes. For weak quasiperiodic modulation, \( \lambda_{1} = 0.1 \) [Fig.~\ref{fig:fig4}(a)], the wave packet spreads ballistically throughout the lattice, forming a well-defined light-cone structure typical of an extended phase with delocalized eigenstates. Increasing the potential to \( \lambda_{1} = 0.7 \) [Fig.~\ref{fig:fig4}(b)] qualitatively alters the behavior: the propagation becomes slower and shows the bimodal distribution. The wave packet shows the intermediate phase, in which transport is neither fully ballistic nor fully suppressed. When the potential is strengthened to \( \lambda_{1} = 2.05 \) [Fig.~\ref{fig:fig4}(c)], the wave packet remains strongly localized near its initial position, indicating a fully localized phase. Only negligible spreading is visible, reflecting the dominance of the quasiperiodic potential over tunneling. Interestingly, a further increase to \( \lambda_{1} = 2.7 \) [Fig.~\ref{fig:fig4}(d)] leads to a reentrant behavior, the wave packet exhibits partial spreading also shows the bimodal type of distribution. 

\begin{figure}[t]
\centering
\includegraphics[width=1.0\columnwidth]{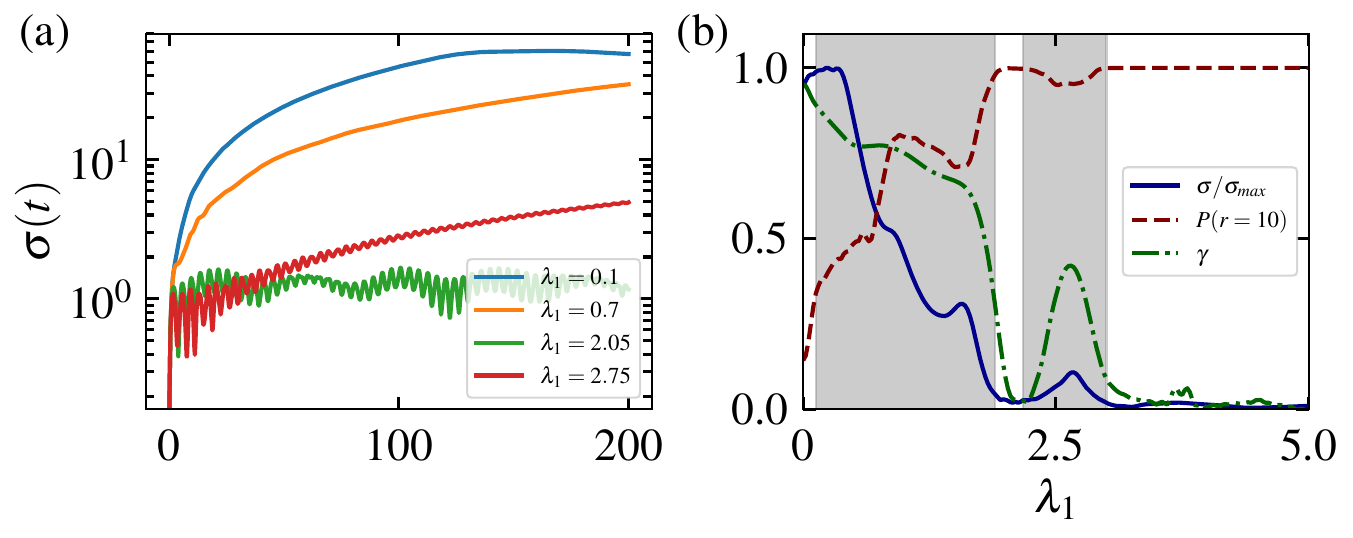}
\caption{(a) Time evolution of the root-mean-square displacement $\sigma(t)$ as a function of time $(t)$ for different values of the quasiperiodic strength $\lambda_{1}=0.1, 0.7, 2.05, 2.75$. (b) $\sigma/\sigma_{max}$ (blue solid line) and survival probability $P(r=10)$ (red solid line) and diffusion exponent $\gamma$ (green dash-dotted line), plotted as functions of the quasiperiodic potential strength $\lambda_1$. The gray shaded region indicates the intermediate region.
}
\label{fig:fig5}
\end{figure}

\begin{figure*}
    \centering
    \includegraphics[width=1.0\linewidth]{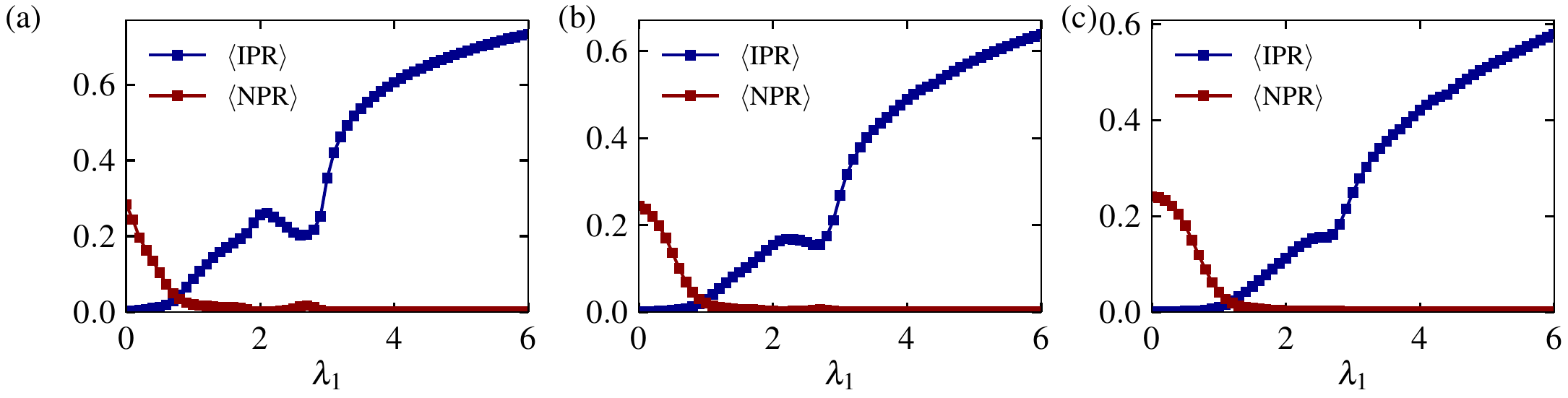}
    \caption{$\langle \mathrm{IPR} \rangle$ and $\langle \mathrm{NPR} \rangle$ characterize the localization behavior of the system as a function of the quasiperiodic strength $\lambda_1$. The results are shown for different system sizes and particle numbers: (a) $L=89$, $N_p=2$; (b) $L=34$, $N_p=3$; and (c) $L=21$, $N_p=4$ with interaction strength $V=1$.}
    \label{fig:fig6}
\end{figure*}



To characterize the dynamical behavior of the system, we compute two dynamical quantities obtained from the time-evolved wave function $\psi_j(t)$. The first is the root-mean-square (RMS) displacement, defined as
\begin{equation}
\sigma(t)=\left[\sum_{j=1}^{L}(j-j_0)^2|\psi_j(t)|^2\right]^{1/2},
\end{equation}
where the initial position is taken at $j_0=L/2$. In the localized phase, the wave packet remains confined near its initial site, resulting in a small RMS displacement, whereas extended states exhibit substantial spreading. The intermediate phase is characterized by an intermediate degree of spreading. We denote the long-time value by $\sigma_t$ and introduce the normalized quantity $\sigma_t/\sigma_{\max}$, where $\sigma_{\max}$ is the reference value obtained for the fully extended case ($\lambda_1=0$). Accordingly, $\sigma_t/\sigma_{\max}$ approaches unity in the extended regime, becomes small in the localized regime, and takes intermediate values in the intermediate regime. The second diagnostic is the survival probability,
\begin{equation}
P_r(t)=\sum_{j=\lceil L/2\rceil-r}^{\lceil L/2\rceil+r}|\psi_j(t)|^2,
\end{equation}
which measures the probability of finding the particle within a region of width $2r+1$ centered around its initial position. In the long-time limit, $P_r$ is expected to be small in the extended regime, close to unity in the localized regime, and intermediate in the partially spreading regime. 

Figures~\ref{fig:fig5}(a) and ~\ref{fig:fig5}(b) present the corresponding dynamical behavior. In Fig.~\ref{fig:fig5}(a) we show the time evolution of $\sigma(t)$ for different values of $\lambda_1$. For weak quasiperiodic modulation, $\lambda_1=0.1$ and $0.7$, the RMS displacement grows substantially, indicating pronounced wave-packet spreading. In contrast, for $\lambda_1=2.05$ and $2.75$, the displacement remains comparatively small and exhibits temporal fluctuations, consistent with suppressed transport and localized behavior. To further examine these transitions, Fig.~\ref{fig:fig5}(b) shows the normalized RMS displacement $\sigma_t/\sigma_{\max}$, survival probability $P(r=10)$, and diffusion exponent $\gamma$ as functions of $\lambda_1$. The normalized RMS displacement and survival probability provide complementary information about the extent of wave-packet spreading and confinement, respectively. Their variations, together with the behavior of $\gamma$, reveal the successive changes in the transport properties as the potential strength increases. In particular, the recovery of finite RMS displacement and diffusion exponent after their suppression signals the reappearance of wave-packet spreading, thereby identifying the reentrant intermediate regime. The gray-shaded regions indicate the intermediate regimes separating the extended and localized behavior. The diffusion exponent is obtained by fitting the time dependence of the RMS displacement to the power-law relation $\sigma(t)\propto t^\gamma$. Here, $\gamma\simeq 1$ corresponds to ballistic transport, while $0<\gamma<1$ describes subdiffusive or superdiffusive behavior, depending on its value. In the localized regime, $\gamma$ approaches zero, indicating strongly suppressed wave-packet spreading. These results demonstrate the reentrant nature of the localization behavior through the combined signatures of wave-packet spreading, survival probability, and diffusion exponent.

\subsection{Effect of interaction}

We now turn to the stability of such localization phenomena in the presence of particle-particle interactions, which has been widely explored. 
In isolated quantum systems, interactions can drive a transition between ergodic and many-body localized (MBL) regimes, the latter being characterized by the breakdown of thermalization and the persistence of memory of initial conditions~\cite{MBL1, MBL3, MBL4, MBL5}. The associated nonergodic behavior is reflected in anomalous transport and entanglement properties of highly excited eigenstates~\cite{Nandkishore_2015, RevModPhys.91.021001, v988-qdsx, Sierant_2025, Abanin2017, PhysRevB.96.060203, PhysRevB.97.104204}. Quasiperiodic systems provide a particularly useful setting for exploring MBL, as they enable the investigation of localization and thermalization without introducing random disorder. In this context, understanding how phonon-induced reentrant localization evolves with increasing particle number and interaction strength remains an important open question, linking polaronic dressing and quasiperiodicity to the emergence of many-body localization.

To investigate this interplay, we incorporate a nearest-neighbor density–density interaction into the Hamiltonian in Eq.~\ref{eq1}.
The resulting interacting Hamiltonian is given by
\begin{equation}
\mathcal{H}_{\mathrm{int}}
=
\mathcal{H}+\mathcal{H}_V,
\qquad
\mathcal{H}_V=V\sum_i n_i n_{i+1},
\label{eq:interacting_full}
\end{equation}
where $V$ denotes the nearest-neighbor particle-particle 
interaction strength. Using the LF generator defined in 
Eq.~\eqref{eq5}, we obtain
\begin{align}
[S,n_i]
&=\sum_j\alpha_j
[n_j(b_j^\dagger-b_j),n_i]
\nonumber\\
&=\sum_j\alpha_j\Big(
[n_j,n_i](b_j^\dagger-b_j)
\nonumber\\
&\qquad\qquad
+n_j[b_j^\dagger-b_j,n_i]
\Big)
=0,
\end{align}
since $[n_j,n_i]=0$ and $[b_j^{(\dagger)},n_i]=0$.
Consequently,
\begin{equation}
[S,\mathcal{H}_V]
=
V\sum_i\left(
[S,n_i]n_{i+1}+n_i[S,n_{i+1}]
\right)=0.
\end{equation}
The Baker-Campbell-Hausdorff expansion then yields
\begin{align}
\widetilde{\mathcal{H}}_V
&=e^S\mathcal{H}_Ve^{-S}
\nonumber\\
&=\mathcal{H}_V+[S,\mathcal{H}_V]
+\frac{1}{2!}[S,[S,\mathcal{H}_V]]+\cdots
\nonumber\\
&=\mathcal{H}_V
=V\sum_i n_i n_{i+1}.
\label{eq:interaction_invariance}
\end{align}
Thus, the density-density interaction remains exactly 
invariant under the LF transformation, irrespective of 
the spatial dependence of $\alpha_i=g_i/\omega_0$.
Combining all the transformed terms, we obtain
\begin{align}
\widetilde{\mathcal{H}}_{\mathrm{int}}
&=
-J\sum_i\left(
c_i^\dagger c_{i+1}X_i^\dagger X_{i+1}
+\mathrm{H.c.}\right)
\nonumber\\
&\quad
+\sum_i(\epsilon_i-\omega_0\alpha_i^2)n_i
+\omega_0\sum_i b_i^\dagger b_i
\nonumber\\
&\quad
+V\sum_i n_i n_{i+1}.
\label{eq:transformed_interacting}
\end{align}
Following the zero-phonon projection, the effective 
interacting polaron Hamiltonian becomes
\begin{align}
\mathcal{H}_{\mathrm{eff}}^{\mathrm{int}}
&=
-\sum_i J_{i,i+1}^{\mathrm{eff}}
\left(c_i^\dagger c_{i+1}+\mathrm{H.c.}\right)
\nonumber\\
&\quad
+\sum_i\epsilon_i^{\mathrm{eff}}n_i
+V\sum_i n_i n_{i+1},
\label{eq:effective_interacting}
\end{align}

\subsubsection{Dilute limit}

At first we examine the localization properties of the interacting system in the low-particle-density regime for different system sizes and particle numbers ($N_p$). Here, we calculate the $\langle \text{IPR} \rangle$ and $\langle \text{NPR} \rangle$ as functions of the quasiperiodic potential strength $\lambda_1$. 
The results for $(L,N_p)=(89,2)$, $(34,3)$, and $(21,4)$ are shown in Figs~\ref{fig:fig6}(a), (b), and (c), respectively. While for the noninteracting regime, the system exhibits reentrant localization behavior, 
in the presence of finite interactions, however, this behavior is progressively suppressed with the increase in particle number. As shown in Fig.~\ref{fig:fig6}(a), for $L=89$ and $N_p=2$, the IPR exhibits a noticeable nonmonotonic feature at intermediate values of $\lambda_1$, indicating that a remnant of the reentrant behavior survives in this regime. Nevertheless, this feature is less pronounced than in the noninteracting case, suggesting that interactions already tend to weaken the reentrant localization behavior even at low particle numbers. Upon increasing the particle number to $N_p=3$ and $N_p=4$, as shown in Figs.~\ref{fig:fig6}(b) and (c), respectively, the intermediate nonmonotonic feature becomes progressively less pronounced. The IPR increases more smoothly with $\lambda_1$, while the NPR decreases rapidly toward zero, indicating an increasingly strong suppression of spatial extension. In particular, for $N_p=4$, the pronounced reentrant signature observed in the noninteracting regime is no longer clearly visible. These results suggest that the reentrant localization behavior is 
suppressed by the combined effects of finite interactions and increasing particle number. With this inference in hand, we now examine the situation at half-filling. 


\begin{figure*}
    \centering
    \includegraphics[width=1.0\linewidth]{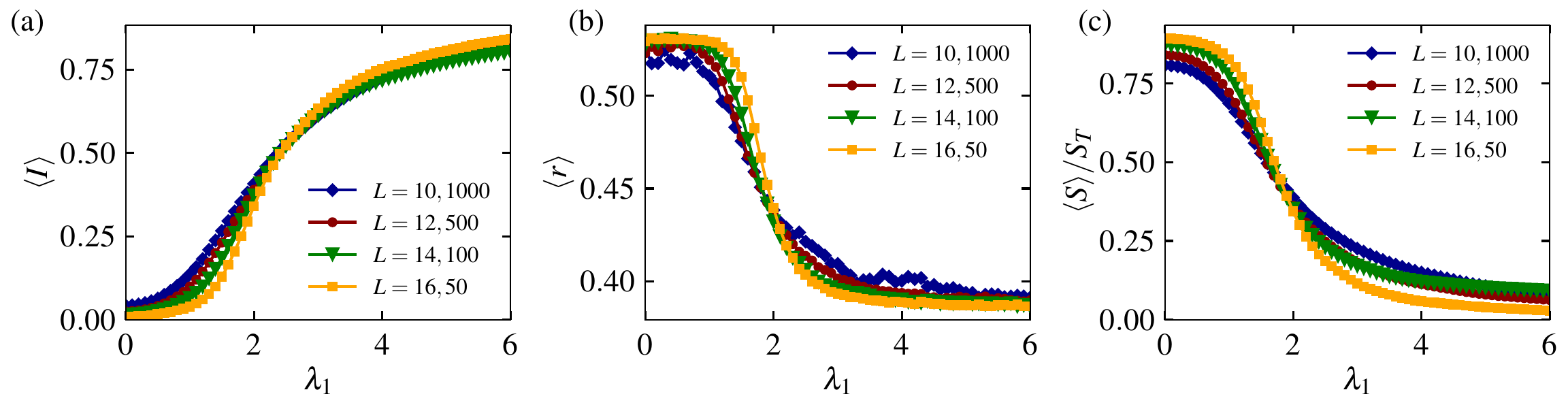}
    \caption{(a) Mean inverse participation ratio \(\langle \mathrm{I} \rangle\), (b) mean adjacent gap ratio \(\langle r \rangle\), and (c) entanglement entropy as functions of the quasiperiodic potential strength \(\lambda_1\). Blue diamonds, red circles, green triangles, and orange squares represent system sizes \(L=10, 12, 14,\) and \(16\), respectively, with solid lines connecting the data points. The other parameters are fixed at \(\lambda_2=1\) and $V=1$. The number of phase realizations used for averaging is \(1000, 500, 100,\) and \(50\) for \(L=10, 12, 14,\) and \(16\), respectively.}
    \label{fig:fig7}
\end{figure*}

\subsubsection {Half-filled limit}
We now investigate the full many-body limit by considering a system at half-filling and varying $\lambda_1$ while fixing $\lambda_2=1$. 
The localization properties of the many-body eigenstates are characterized by the IPR, defined as
\[
\mathcal I_n =
\frac{1}{1-f}
\left[
\frac{1}{fL}\sum_{j=1}^{L}
\langle n_j\rangle^2-f
\right],
\]
where \(L\) is the system size, \(f=N/L\) is the filling fraction, \(N\) is the total number of particles, and \(\langle n_j\rangle_n=\langle\psi_n|\hat n_j|\psi_n\rangle\) is the local particle density at site (j) in the (n)-th many-body eigenstate. The MIPR, \(\langle\mathcal I\rangle\), is obtained by averaging over the considered eigenstates and quasiperiodic phase ($\phi$) realizations. With this normalization, \(\mathcal I\rightarrow 0\) corresponds to spatially extended states, whereas, \(\mathcal I\rightarrow 1\) indicates fully localized states. We plot MIPR in Fig.~\ref{fig:fig7}(a) as a function of $\lambda_1$ for different system sizes, $L=10, 12, 14$ and $16$, using $1000, 500, 100$, and $50$ phase ($\phi$) averages, respectively.
We obtain that the MIPR increases with increasing \(\lambda_1\). At weak potential strength, its relatively small value indicates that the particle densities are comparatively delocalized. With increasing \(\lambda_1\), the MIPR increases substantially, indicating an enhanced spatial concentration of the many-body eigenstates. This behavior suggests that the quasiperiodic potential increasingly suppresses delocalization and favors localization. The differences between the curves for \(L=10\), \(12\), and \(14\), particularly at large \(\lambda_1\), also indicate appreciable finite-size effects.

We characterise this behaviour of delocalization to localization by using the mean adjacent gap ratio in the many-body spectrum, which is defined as 
\[
r_n=
\frac{\min(\delta_n,\delta_{n+1})}
{\max(\delta_n,\delta_{n+1})},
\] 
where, $\delta_n=E_{n+1}-E_n,$
are the adjacent energy-level spacings and $(E_n)$ are the ordered many-body eigenvalues. The delocalized or thermal phase exhibits Wigner–Dyson level statistics, characterized by a mean gap ratio of \(\langle r\rangle = 0.53\). In contrast, the MBL phase is characterized by a Poisson distribution, with \(\langle r\rangle\simeq0.386\), reflecting the absence of level repulsion and the uncorrelated nature of the energy levels.
Figure~\ref{fig:fig7}(b) depicts the mean gap ratio $\langle r\rangle$ plotted as a function of $\lambda_1$ computed using system sizes and phase averaging considered to compute the MIPR. We obtain that the mean gap ratio is close to the Wigner–Dyson value at weak potential strength, indicating strong level repulsion and spectral correlations characteristic of an ergodic regime. As \(\lambda_1\) increases, \(\langle r\rangle\) decreases rapidly and approaches the Poisson distribution value at large potential strength. The suppression of level repulsion indicates that the energy levels become progressively less correlated, providing evidence for a transition from ergodic behavior toward a non-ergodic, localization-dominated regime. The similar behavior observed for the different system sizes at large \(\lambda_1\) supports this interpretation.

We further investigate the entanglement properties by calculating the bipartite von Neumann entanglement entropy. For a subsystem \(A\) comprising the left half of the system, the reduced density matrix is defined as
\(
\rho_A^{(n)}
=\operatorname{Tr}_{B}
\left(|\psi_n\rangle\langle\psi_n|\right),
\)
where (B) denotes the complementary subsystem. The entanglement entropy is then
\[
S_A^{(n)}
=-\operatorname{Tr}_A
\left[\rho_A^{(n)}\ln\rho_A^{(n)}\right].
\]
Now we normalize the average entanglement entropy by the thermal Page value,
\(
S_T=(LH(f)-1)/2
\)
\cite{Page_value},
where
\(H(f)=-f\ln f-(1-f)\ln(1-f).
\)
Thus, we examine the normalized quantity \(\langle S_A\rangle/S_T\), where the average is taken over the eigenstates and phase realizations used in the calculation. In an ergodic thermal regime, the entanglement entropy follows a volume law and approaches the thermal value.  In a conventional many-body-localized regime, the entropy is strongly suppressed relative to the thermal value, and the ratio tends to zero in the thermodynamic limit when the entropy follows an area law.
The results in Fig.~\ref{fig:fig7}(c) show that the normalized entanglement entropy decreases with increasing \(\lambda_1\). At weak potential strength, the relatively large entropy indicates substantial entanglement between the two subsystems, consistent with the ergodic behavior observed in the level statistics. As the potential strength increases, the entropy decreases sharply, indicating a reduction in the quantum correlations between the two halves of the system. At large \(\lambda_1\), the normalized entropy becomes small compared with the thermal scale, supporting the emergence of localization-dominated eigenstates. 

This analysis clearly suggests that the phonon-induced re-entrant localization transition of the single-particle regime is extremely sensitive to inter-particle interaction. 

\section{Conclusion}
\label{conclusion}

In summary, localization phenomena in a one-dimensional quasiperiodic lattice with spatially modulated electron-phonon (el-ph) coupling have been investigated. Using the Lang-Firsov transformation, an effective polaronic Hamiltonian is obtained in which both the onsite potential and hopping amplitudes are renormalized by the el-ph coupling. This renormalization breaks the self-duality of the conventional Aubry-Andr\'e model, giving rise to a richer localization landscape. In the noninteracting regime, a pronounced reentrant localization 
transition emerges with increasing quasiperiodic potential strength. 
These results establish spatially modulated el-ph coupling as a mechanism for inducing reentrant localization in quasiperiodic systems.

The role of interactions is further examined at finite particle densities. The reentrant behavior is progressively suppressed with increasing particle number: a weakened reentrant feature persists for two particles, becomes less pronounced for three particles, and is no longer clearly distinguishable for four particles within the parameter range considered. At half filling, however, 
a crossover from an ergodic regime at weak quasiperiodic modulation toward a localization-dominated regime at stronger modulation is obtained, which is consistent with the emergence of many-body localization.
Taken together, these results demonstrate that spatially modulated el-ph coupling provides a route to reentrant localization in the single-particle regime, while interactions and finite particle density substantially suppress the localization phenomenon. The contrasting behavior across particle densities highlights the interplay between quasiperiodicity, polaronic renormalization, and many-body correlations in determining localization properties.

\section*{Acknowledgment}
S.R.P. acknowledges the financial support from the Institute of Atomic and Molecular Sciences, Academia Sinica, Taiwan. S.R. acknowledges the financial support from the Indian Institute of Technology, Bhubaneswar through its Institute postdoctoral fellowship. H.K.S. acknowledges financial support from the United Arab Emirates University under the Startup Grant No. G00004974, UPAR Grant G00005479, and UAEU-AUA Grant G00005522.

\bibliography{ref}

\end{document}